\documentclass[superscriptaddress,twocolumn,showpacs,preprintnumbers,amsmath,amssymb,prl,10pt,aps]{revtex4-1}
\usepackage{graphicx}
\usepackage{dcolumn}
\usepackage{bm}
\usepackage{subfigure}
\usepackage{multirow}
\usepackage{soul}
\usepackage{float}
\usepackage[normalem]{ulem}
\usepackage[usenames,dvipsnames]{xcolor}
\usepackage{bbold}
\usepackage{hyperref} 

\usepackage{orcidlink}

\hypersetup{backref,pdfpagemode=FullScreen,colorlinks=true,linkcolor=NavyBlue,citecolor=BrickRed}

\begin{document}

\title{Geometrically induced heavy fermions in a kagome-derived mosaic lattice}

\author{Matteo Crispino\,\orcidlink{0000-0002-7019-298X}}
\email{matteo.crispino@unibo.it}
\affiliation{Department of Physics and Astronomy, Alma Mater Studiorum, University of Bologna, 40127 Bologna, Italy}
\author{Ludovica Zullo\,\orcidlink{0000-0001-8347-5658}}
\affiliation{Institut für Theoretische Physik und Astrophysik and Würzburg-Dresden Cluster of Excellence ctd.qmat, Universität Würzburg, 97074 Würzburg, Germany}
\author{Arka Bandyopadhyay\,\orcidlink{0000-0003-3386-4289}}
\affiliation{Institut für Theoretische Physik und Astrophysik and Würzburg-Dresden Cluster of Excellence ctd.qmat, Universität Würzburg, 97074 Würzburg, Germany}
\author{Federico Mazzola\,\orcidlink{0000-0002-5380-4374}}
\affiliation{Department of Physics and Astronomy `Galileo Galilei', University of Padova, Padova, Italy}
\affiliation{CNR-Istituto di Struttura della Materia (CNR-ISM), Strada Statale 14, km 163.5, 34149 Trieste, Italy}
\author{Domenico Di Sante\,\orcidlink{0000-0001-9956-1411}}
\affiliation{Department of Physics and Astronomy, Alma Mater Studiorum, University of Bologna, 40127 Bologna, Italy}
\author{Giorgio Sangiovanni\,\orcidlink{0000-0003-2218-2901}}
\affiliation{Institut für Theoretische Physik und Astrophysik and Würzburg-Dresden Cluster of Excellence ctd.qmat, Universität Würzburg, 97074 Würzburg, Germany}
\author{Niklas Witt\,\orcidlink{0000-0002-2607-4986}}
\email{niklas.witt@uni-bielefeld.de}
\affiliation{Faculty of Physics, Bielefeld University, Universitätsstraße 25, 33615 Bielefeld, Germany}

\date{\today}
\begin{abstract}

The recently synthesized kagome-derived mosaic-lattice compound Cs$_3$V$_9$Te$_{13}$ exhibits a remarkably large Sommerfeld coefficient, indicative of strongly enhanced electronic masses.
The microscopic mechanism of this behavior, however, is not yet understood. Combining density functional theory with slave-spin mean-field calculations, we uncover a pronounced orbital selectivity in which a single V-$3d$ orbital develops strongly renormalized quasiparticles, while the remaining orbitals retain their itinerant character. We trace this differentiation to the mosaic lattice geometry and its symmetry-imposed restrictions on interorbital hybridization, which selectively reduce the itineracy of the most correlated orbital.
Our results establish lattice geometry as a route to engineering orbital-selective correlations and identify Cs$_3$V$_9$Te$_{13}$ as a \textit{d}-electron heavy-fermion material.

\end{abstract}


\maketitle

\emph{Introduction --} How lattice geometry and electronic interactions together determine the properties of correlated materials is one of the fundamental questions of condensed matter physics. Kagome metals offer a 
particularly fertile setting to address this question~\cite{Di-Sante_Kagome-Review,Wang_Kagome-Review,Sangiovanni_Kagome-News}. Their defining network of corner-sharing triangles combines geometric frustration with quantum interference, giving rise to characteristic electronic features such as Dirac crossings and flat bands~\cite{Kang_CoSn,Kiesel_Kagome-Interference,dubbelman2026coexisting,Di-Sante_Bilayer-Kagome,Li_Zeeman-Kagome}. Among them, the AM$_3$Pn$_5$ family (with A = K, Rb, Cs, M = Ti, V, Cr, and Pn = Sb, Bi), has attracted considerable attention due to its diverse spectrum of physical properties, ranging from unconventional superconductivity and topological properties to magnetism and strongly correlated features~\cite{Ortiz_First-Kagome-V,Zhao_Cascade-Kagome,Wu_Unconventional-Pairing,Neupert_CDW-Kagome,Liu_V-135-PD,Crispino-135-Kagome,Bigi_Pomeranchuk-CsTi3Sb5,Mazzola_Ti-Kagome,Wilson_Kagome-V-135,Jiang_Kagome-V-135,Liu_Cr-135-Pressure,Chatzieleftheriou_Cr-Pressure,Xie_Cr-135-Qimiao}. This raises a natural question: how does modifying the underlying lattice geometry affect the electronic properties of kagome-derived materials?

The recently synthesized compound Cs$_3$V$_9$Te$_{13}$~\cite{Liu_Mosaic-Kagome,Xiao_Mosaic-Kagome,Zhao_Kagome-Mosaic} realizes precisely such a geometric modification. Its lattice structure derives from the kagome net by rotating every third triangle by $60^\circ$, thereby forming a mosaic lattice composed of triangles, quadrilaterals, and pentagons. Despite retaining kagome-like bands, Cs$_3$V$_9$Te$_{13}$ exhibits electronic properties markedly different from those of its V-based kagome relatives. These include Curie--Weiss behavior above a magnetic transition of about 47~K~\cite{Liu_Mosaic-Kagome,Zhao_Kagome-Mosaic} and non-Fermi liquid transport~\cite{Liu_Mosaic-Kagome}. In particular, its Sommerfeld coefficient $\gamma$ reaches 196\,--\,256 mJ mol$^{-1}$ K$^{-2}$~\cite{Liu_Mosaic-Kagome,Xiao_Mosaic-Kagome,Zhao_Kagome-Mosaic}, several times larger than those reported for other V-based kagome metals CsV$_3$Sb$_5$ and CsV$_6$Sb$_6$~\cite{Yang_AV3Sb5-Sommerfeld,Liu_V-135-PD,Song_Kagome-Kondo-166}. Even the more strongly correlated Cr-based kagome metals CsCr$_6$Sb$_6$ and CsCr$_3$Sb$_5$ exhibit smaller values of $\gamma\sim$75\,--\,105 mJ mol$^{-1}$ K$^{-2}$~\cite{Song_Kagome-Kondo-166,Liu_Cr-135-Pressure}. Notably, a comparable value $\gamma \sim$ 93 mJ mol$^{-1}$ K$^{-2}$ is reported for the isostructural Ti-based mosaic compound Cs$_3$Ti$_9$Te$_{13}$~\cite{Xiao_Cs3Ti9Te13}. Taken together, these observations suggest that the mosaic-lattice architecture may provide a structural route to enhanced electronic correlations, complementing the correlation enhancement achieved through chemical substitution in kagome metals~\cite{Crispino-135-Kagome}.

Interestingly, previous density functional theory (DFT) calculations indicate that the low-energy electronic states of Cs$_3$V$_9$Te$_{13}$ are predominantly of V-$d$ character~\cite{Liu_Mosaic-Kagome,Zhao_Kagome-Mosaic}, in contrast to conventional 135 kagome metals, where the low-energy electronic states exhibit substantial hybridization between transition-metal $d$ and ligand $p$ orbitals~\cite{Crispino-135-Kagome}.
In combination with the strongly enhanced Sommerfeld coefficient, this hints at a behavior compatible with a d-electron system, showing heavy-fermion like features.
Unlike conventional $f$ heavy-fermions, where localized $f$ electrons hybridize with distinct itinerant conduction electrons, such \textit{$d$-electron heavy-fermion} scenario involves heavy and itinerant quasiparticles originating from the same $d$ shell. A similar behavior has already been reported in iron-based superconductors~\cite{Crispino_d-electron-HF, Hardy_BaFe2As2_SS}, the frustrated spinel oxide LiV$_2$O$_4$~\cite{Oh_LiVO-Hund-Flat-Band}, and Cr-based kagome metals~\cite{Wang_Kagome-HF}. However, the microscopic origin of the enhanced correlations in Cs$_3$V$_9$Te$_{13}$ remains unknown.

\begin{figure*}[ht!]
    \includegraphics[width=1\textwidth]{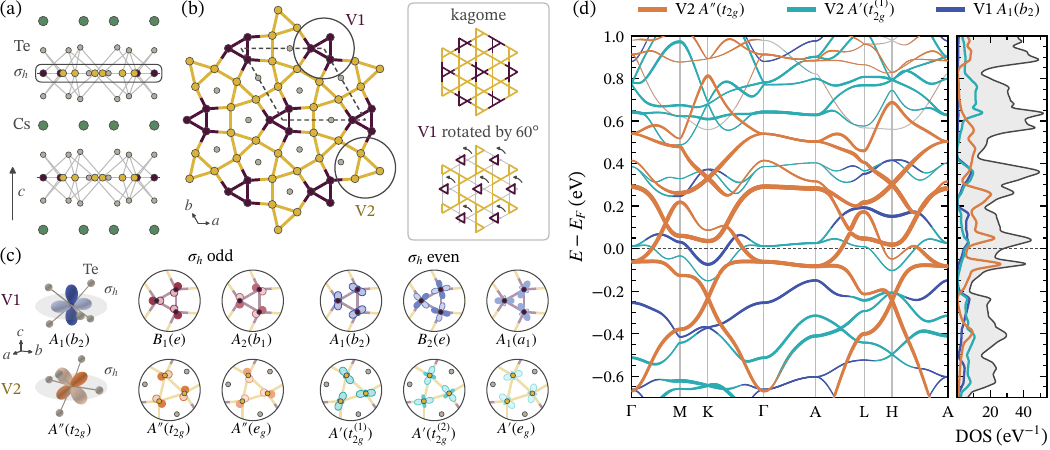}
    \caption{Crystal structure, V-$d$ orbital classification, and electronic structure of Cs$_3$V$_9$Te$_{13}$. (a) Side view along the $a$ direction of the V--Te planes separated by Cs. Each V--Te network lies in a horizontal mirror plane $\sigma_h$. (b) Top view of the V--Te layer of (a), with the in-plane Te (small gray circles) and unit cell (dashed). Two inequivalent V atoms exist, with V1 forming isolated trimer and V2 connected triangles. The inset shows how the mosaic structure is derived from rotating by $60^\circ$ the V1 trimer in the ideal kagome net. (c) Crystal-field orbitals of V1 (top row) and V2 (bottom row). Each is labeled by its irreducible representation of the site group ($C_{2v}$ for V1, $C_s$ for V2), with the corresponding orbital of the Te ligand cage in parentheses (square pyramid for V1, octahedron for V2). Left: the three-dimensional pictures show V1 $A_1(b_2$) and V2 $A^{\prime\prime}(t_{2g})$ in their Te cages. Right: Top views of orbital arrangements. Orbitals are grouped by their parity under $\sigma_h$. (d) Band structure and density of states (DOS) of the V-$d$ Wannier model. Fatbands (colored by the dominant orbital) and projected DOS of the three most correlated orbitals (c.f.~Fig.~\ref{fig:ZvsU_Sommerfeld}) are indicated by respective colored lines.}
    \label{fig:geometry_bandstructure}
\end{figure*}

In this Letter, by combining DFT and slave-spin mean-field (SSMF) calculations, we provide a microscopic explanation of the electronic correlations in the kagome-derived mosaic lattice. We uncover a pronounced orbital selectivity, with one V-$d$ orbital developing strong mass renormalization while the remaining orbitals retain comparatively itinerant character. We trace this behavior to the interplay of geometry- and symmetry-constrained hybridization and interaction-driven changes in orbital filling.


\emph{Band structure and geometry --} Cs$_3$V$_9$Te$_{13}$ (space group $P\bar{6}2m$) is a layered material of V--Te slabs separated by Cs layers [Fig.~\ref{fig:geometry_bandstructure}(a)]. All V atoms within a layer lie in the crystal mirror plane $\sigma_h$ and form the mosaic net shown in Fig.~\ref{fig:geometry_bandstructure}(b). This net is a kagome lattice with one of every three triangles rotated by $60^\circ$ [inset of Fig.~\ref{fig:geometry_bandstructure}(b)]. The rotated triangles form compact V1 trimers at the unit-cell corners, while the V2 atoms form two larger triangles per cell. Together, these V1 and V2 units tile the plane with triangles, quadrilaterals, and pentagons. The in-plane Te atoms occupy the pentagons and form, together with the Te atoms above and below the plane, square-pyramidal cages around V1 and octahedral cages around V2. Both V sites are invariant under $\sigma_h$, which notably is the only site symmetry of V2.

DFT calculations show that the bands near the Fermi energy $E_\mathrm{F}$ derive predominantly from V-$d$ orbitals, with Te-$p$ contributions lying mainly at lower energies~\cite{Liu_Mosaic-Kagome,Xiao_Mosaic-Kagome,Zhao_Kagome-Mosaic,Crispino-Supp}. Unlike the 135 kagome metals~\cite{Crispino-135-Kagome}, a description in terms of V-$d$ orbitals alone is therefore sufficient for the low-energy electronic structure. We construct a Wannier model comprising the five $d-$ orbitals on each of the nine V atoms per unit cell (three V1 and six V2). The Wannier functions incorporate the Te-$p$ admixture through their tails and the resulting 45-orbital model accurately captures the DFT band structure~\cite{Crispino-Supp}. As shown in Fig.~\ref{fig:geometry_bandstructure}(d), the bands disperse only weakly along $\Gamma$--A, reflecting the quasi-two-dimensional character of the V--Te layers. 

We express the Wannier model in the crystal-field basis of each V site and label the orbitals by the irreducible representations of the site-symmetry group ($C_{2v}$ for V1 and $C_s$ for V2), followed by the corresponding orbital of the ideal Te cage in parentheses, as shown in Fig.~\ref{fig:geometry_bandstructure}(c). Since $\sigma_h$ is a symmetry of both sites, every orbital has definite even or odd parity under it. Hopping between orbitals of opposite parity therefore vanishes within a layer and only weak hopping between layers couples them. The $d$ manifold thus splits into two nearly independent parity sectors.

The most prominent features of the band structure near $E_\mathrm{F}$ originate from a single orbital, V2 $A^{\prime\prime}(t_{2g})$ [Fig.~\ref{fig:geometry_bandstructure}(d)]. Its bands form a typical kagome-like dispersion for the V2 network with Dirac crossings at K and flat segments close to $E_\mathrm{F}$, giving rise to sharp peaks in the density of states. These bands keep a well-defined orbital character because their odd parity under $\sigma_h$ forbids in-plane hybridization with the even orbitals. The latter form broad bands and account for most of the remaining spectral weight at $E_\mathrm{F}$. Within the odd sector, the other orbitals lie predominantly at higher energies. The closest in energy is V1 $B_1(e)$, which also provides an additional hopping path between V2 sites~\cite{Crispino-Supp}.

\begin{figure}
    \centering
    \includegraphics[width=1\columnwidth]{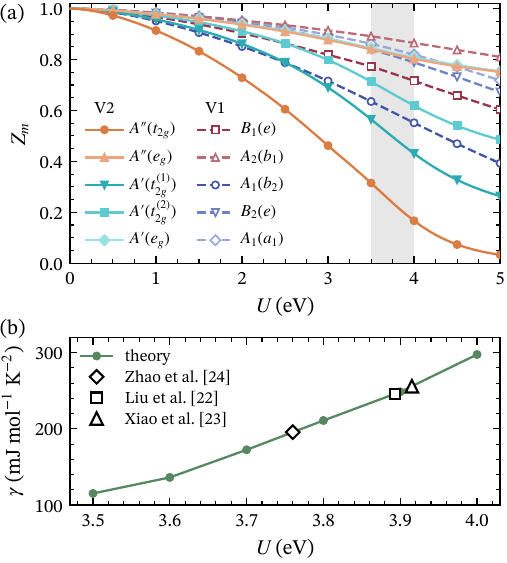}
    \caption{(a) Orbital-resolved quasiparticle weights $Z_m$ of the ten V-$d$ orbitals as a function of $U$, obtained from slave-spin mean-field theory with $J/U=0.2$. Solid lines with filled symbols denote V2 orbitals, dashed lines with open symbols V1 orbitals with labels in Fig.~\ref{fig:geometry_bandstructure}(c). Lines connect computed points, spaced by $\Delta U = 0.1$ eV, and symbols are shown every 0.5 eV. The shaded region marks the range of $U$ shown in (b). (b) Sommerfeld coefficient $\gamma$ obtained from the SSMF calculations. Open symbols refer to the measured values of Refs.~\cite{Liu_Mosaic-Kagome,Xiao_Mosaic-Kagome,Zhao_Kagome-Mosaic}.
    }
    \label{fig:ZvsU_Sommerfeld}
\end{figure}

\emph{Electron correlations and Sommerfeld coefficient --}
We describe the interaction among the electrons through the multi-orbital Hubbard model~\cite{Hubbard_Hubbard_Ham,Kanamori_Kanamori_Ham}. We solve it using the slave-spin mean-field (SSMF) approach~\cite{deMedici_SSMF_OSMT,Crispino_SSMF_AFM}, which is particularly suitable to deal with many interacting orbitals~\cite{deMedici_Vietri}. We consider density-density interactions only, for which DFT+SSMF calculations show good agreement with experimental Sommerfeld coefficients~\cite{Hardy_BaFe2As2_SS,Crispino_d-electron-HF}. 
Due to their different local environments, the two V-species give rise to two inequivalent interacting problems, one for each of the 5 \textit{3d-}orbitals of V1 and V2, respectively. 
All calculations are performed at zero temperature and at a fixed filling of 22 electrons in the V-3\textit{d} manifold, as given by the formal valence count (Cs$^+$, Te$^{2-}$), consistent with the DFT band structure~\cite{Crispino-Supp}.
We fix the ratio between the Hund's coupling $J$ and the local Coulomb interaction $U$ to be $J=0.20 U$, in agreement with previous studies of kagome metals~\cite{Di-Sante_Kagome-Scaling,Liu_CsCr6Sb6-DMFT}. Further details on the calculations and the robustness of the choice of $J$ are reported in the Supplementary Material~\cite{Crispino-Supp}. 

Within SSMF, electronic correlations are encoded in the orbital resolved quasiparticle weights $Z_m$, i.e., the inverse of the mass enhancement of orbital $m$. They range from unity in the non-interacting limit to zero, which marks a Mott metal-to-insulator transition. The results are summarized in Fig.~\ref{fig:ZvsU_Sommerfeld}(a), which shows $Z_m$ as a function of $U$. Increasing the interaction strongly favors orbital selectivity: for $U \geq 3.5$ eV, the even orbitals $Z_{A^{\prime}(t^{(1)}_{2g})}$, $Z_{A^{\prime}(t^{(2)}_{2g})}$, and $Z_{A_1(b_{2})}$ show signs of moderate correlations ($Z_m\sim$ 0.6), while the odd orbital $Z_{A^{\prime\prime}(t_{2g})}$ is clearly separated and drops to about 0.2 at $U=3.9$ eV, making V2 $A^{\prime\prime}(t_{2g})$ the most correlated orbital of the $d$ manifold. All the remaining orbitals are weakly correlated. Such pronounced orbital selectivity, together with the strong mass renormalization of V2 $A''(t_{2g})$, is indicative of Hund physics~\cite{deMedici_Giovannetti_Capone,Yin_Haule_Kotliar_FeSC_Magnetizations,Bascones_Review,deMedici_Hassan_OSMT,Lanata_Orbital_Selectvity,deMedici_Hund_corr} and suggests classifying Cs$_3$V$_9$Te$_{13}$ as a \textit{Hund metal}~\cite{Georges_deMedici_Mravlje_Rev,deMedici_Hund_rev,Georges_Hund-Metal}. The orbital selectively favors a situation in which a fraction of the $d$ electrons become heavy and prone to Mott-like localization, while remaining hybridized with the lighter itinerant $d$ electrons. This mirrors $f-$electron heavy-fermion compounds, but within the $d-$shell of vanadium~\cite{Crispino_d-electron-HF}.

This scenario is consistent with the large Sommerfeld coefficient $\gamma$.
The experimentally measured values $\gamma \sim 196$\,--\,256 mJ mol$^{-1}$ K$^{-2}$~\cite{Liu_Mosaic-Kagome,Zhao_Kagome-Mosaic,Xiao_Mosaic-Kagome}, although lower than LiV$_2$O$_4$ ($\gamma \sim 420$ mJ mol$^{-1}$ K$^{-2}$)~\cite{Kondo_LiV2O4}, are comparable to those of other \textit{d-}electron heavy fermions, such as YMn$_2$Zn$_{20}$ ($\gamma \sim 280$ mJ mol$^{-1}$ K$^{-2}$)~\cite{Okamoto_YMn2Z20}, Ca-doped Sr$_2$RuO$_4$ ($\gamma \sim 255$ mJ mol$^{-1}$ K$^{-2}$)~\cite{Nakatsuji_Ru}, and the Cr-doped iron-based superconductor CsFe$_2$As$_2$ ($\gamma \sim 270$ mJ mol$^{-1}$ K$^{-2}$)~\cite{Crispino_d-electron-HF}.
For Cs$_3$V$_9$Te$_{13}$, we compute $\gamma$ for $3.5\leq U\leq4.0$~eV, i.e., the orbital-selective range shaded in Fig.~\ref{fig:ZvsU_Sommerfeld}(a), and compare it with the experimental values in Fig.~\ref{fig:ZvsU_Sommerfeld}(b). Within the Fermi-liquid description provided by SSMF, $\gamma$ is directly proportional to the quasiparticle density of states at the Fermi level which grows as the $Z_m$ decrease~\cite{Coleman_HF-Review}. Accordingly, $\gamma$ increases monotonically with $U$. We find good agreement with experiments in Refs.~\cite{Xiao_Mosaic-Kagome,Liu_Mosaic-Kagome} at $U=3.9$~eV, corresponding to $\gamma \sim 249$ mJ mol$^{-1}$ K$^{-2}$. Below, we use this value of $U$ for further analysis without other adjustable parameters. We note that the lower value $\gamma \sim$ 195 mJ mol$^{-1}$ K$^{-2}$ of Ref.~\cite{Zhao_Kagome-Mosaic} was obtained by choosing a different temperature window for the zero-temperature extrapolation of the specific heat  than in Refs.~\cite{Xiao_Mosaic-Kagome,Liu_Mosaic-Kagome}. It lies on the same calculated $\gamma(U)$ curve at a slightly smaller $U\approx3.75$~eV.

\begin{figure}
    \centering
    \includegraphics[width=\columnwidth]{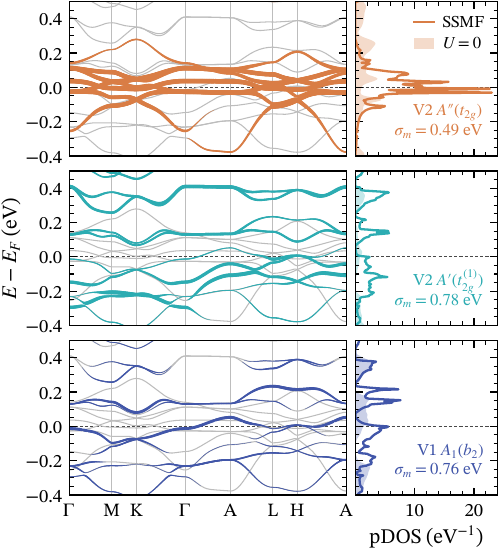}
    \caption{Quasiparticle bands and orbital-projected density of states (pDOS) from slave-spin mean-field (SSMF) calculations at $U = 3.9$~eV and $J/U = 0.2$ for the three most correlated orbitals, V2 $A''(t_{2g})$, V2 $A'(t_{2g}^{(1)})$ and V1 $A_1(b_2)$ (top to bottom). Left: SSMF bands (gray), with fatbands of the respective orbital summed over equivalent V sites. Right: pDOS of the same orbital per V atom, from SSMF (line) and from the non-interacting Wannier model ($U = 0$, filled). Energies are measured from the Fermi level $E_\mathrm{F}$ of each calculation (dashed lines). $\sigma_m$ is the square root of the second centered moment of the $U = 0$ pDOS of orbital $m$ about its on-site energy.}
    \label{fig:SSMF_bands_DOS}
\end{figure}

\emph{Geometry-induced heavy-fermion state --}
To clarify where the heavy quasiparticles reside, we plot in Fig.~\ref{fig:SSMF_bands_DOS} the renormalized band structure with orbital weight for the most correlated orbitals of the two V species, i.e., $A_1(b_2)$ for V1 and $A^{\prime\prime}(t_{2g})$ and $A^\prime(t^{(1)}_{2g})$ for V2. The contribution of the other orbitals is shown in the Supplementary Material~\cite{Crispino-Supp}.
All three most renormalized orbitals contribute to the flat band segments close to the Fermi level near $\Gamma$. Crucially, most of the orbital weight at the Fermi level comes from the V2 $A^{\prime\prime}(t_{2g})$. This is reflected by the spikes in the projected density of states (pDOS), where the $A^{\prime\prime}(t_{2g})$ contribution at $E_\mathrm{F}$ is more than twice that of either $A_1(b_2)$ or $A^\prime(t^{(1)}_{2g})$.
Compared to the non-interacting pDOS (filled regions in Fig.~\ref{fig:SSMF_bands_DOS}), correlations significantly enhance the pDOS at $E_\mathrm{F}$ by flattening the bands and pulling them towards $E_F$. 

The enhanced renormalization and resulting flatness of the V2 $A^{\prime\prime}(t_{2g})$ bands originate from the geometry of the mosaic lattice. As a result of the mirror plane $\sigma_h$ symmetry restrictions on allowed in-plane hopping channels, the hybridization of $A^{\prime\prime}(t_{2g})$ with the remaining itinerant orbitals is intrinsically weaker, favoring its localization. This is quantified by the second centered moment $\sigma_m^2$ of the non-interacting pDOS~\cite{Bulla_sigma,Rohringer_Hubbard-3D,Crispino-135-Kagome}, which equals the total weight of the hybridization function in the crystal field basis~\cite{Koch_Sum-Rules}. For the three most correlated orbitals, we find $\sigma_{A^{\prime\prime}(t_{2g})} \simeq$ 0.5~eV compared to $\sigma_{A^{\prime}(t^{(1)}_{2g})} \sim$ $\sigma_{A_1(b_2)} \simeq$ 0.8~eV, reflecting the weaker hybridization of V2 $A^{\prime\prime}(t_{2g})$. Its enhanced correlations are further favored by its proximity to half-filling: the occupation per spin of V2 $A^{\prime\prime}(t_{2g})$ increases from about 0.28 in the non-interacting limit to 0.45 at $U=3.9$~eV~\cite{Crispino-Supp}. Hence, the combination of geometrically reduced hybridization and interaction-driven changes in orbital filling accounts for the pronounced orbital differentiation. The resulting coexistence of the strongly renormalized V2 $A^{\prime\prime}(t_{2g})$ orbital and the more itinerant orbitals of the V atoms thus realizes the $d$-electron heavy-fermion scenario, with both heavy and light quasiparticles emerging from the same V-$d$ manifold~\cite{Crispino_d-electron-HF, Hardy_BaFe2As2_SS,Oh_LiVO-Hund-Flat-Band,Wang_Kagome-HF}.

\emph{Conclusions --} We have identified the microscopic origin of the enhanced electronic correlations in the recently discovered kagome-derived mosaic compound Cs$_3$V$_9$Te$_{13}$. We trace its large Sommerfeld coefficient to a pronounced orbital differentiation within the V-$d$ manifold: the mosaic geometry suppresses the hybridization of V2 $A^{\prime\prime}(t_{2g})$, favoring its localization and strong mass renormalization, while the remaining orbitals retain a comparatively itinerant character.

Our results establish the mosaic geometry as a means of engineering orbital-selective correlations, whose strength is further controlled by the orbital filling. This suggests routes to further enhancing correlations through chemical substitution. In particular, following the trends identified in the kagome-135 family~\cite{Crispino-135-Kagome} and the filling-dependent paradigm of $d$-electron heavy fermions~\cite{Crispino_d-electron-HF}, moving towards half filling of the transition metal $d$ shell, is expected to further enhance correlations. Consistent with these trends, the Ti-based mosaic Cs$_3$Ti$_9$Te$_{13}$ has a smaller Sommerfeld coefficient than its V-based counterpart, yet remains comparable to other Cr-based kagome metals. This suggests a substantial enhancement from the mosaic structure even at less favorable fillings, making Cr-based mosaics particularly promising candidates for even stronger correlations.

\emph{Acknowledgments --} M.C.~and D.D.S.~acknowledge MUR funding within the FIS2 (n. 1236, 01-08-2023) Project no. FIS-2023-00144 (CUP J53C25001880001). L.Z.~and G.S.~acknowledges financial
support by the Deutsche Forschungsgemeinschaft (DFG, German Research Foundation) under Germany's Excellence Strategy through the W\"urzburg-Dresden Cluster of Excellence on Complexity and Topology in Quantum Matter-ctd.qmat (EXC 2147, project-id 390858490) and through project P5 of the FOR 5249 [QUAST]
by the DFG Nr. 449872909. F.M.~acknowledges MUR funding within the FIS2 (n.~1236, 1-8-2023) Project no.~FIS-2023-03652 (CUP D53C25001950001).


\emph{Data Availability --} The Quantum Espresso data and Wannier model underlying this study can be found at~\cite{DFT_REPO}. Slave-spin mean-field data are not
publicly available upon publication because it is not technically feasible and/or the cost of preparing, depositing, and hosting the data would be prohibitive within the terms of this research project. The data are available from the authors upon reasonable request.

\bibliography{bibmc}

\end{document}